\documentclass[11pt]{article}
\usepackage[T1]{fontenc}
\usepackage[margin=1in]{geometry}
\usepackage{longtable}
\usepackage{array}
\usepackage[table]{xcolor}
\usepackage{biolinum}
\usepackage{newpxtext}
\usepackage{amsthm}
\usepackage{newpxmath}
\usepackage{booktabs,longtable,array}
\usepackage{cite}
\usepackage{pgfplots}
\pgfplotsset{compat=1.18}
\usepackage{algorithm}
\usepackage{algpseudocode}
\usepackage{amsfonts}
\usepackage{amsmath}
\usepackage{anyfontsize}
\usepackage{bbm}
\usepackage{enumerate}
\usepackage{graphicx}
\usepackage{ifthen}
\usepackage{mathtools}
\usepackage{multicol}
\usepackage{physics}
\usepackage{nicematrix}
\usepackage{xparse}
\usepackage{subcaption}
\usepackage{caption}
\usepackage{comment}
\usepackage{booktabs}   
\usepackage{array}      
\usepackage{siunitx} 
\usepackage{tikz}
\usepackage{quantikz}
\usetikzlibrary{shapes, arrows.meta, positioning}
\usepackage{thmtools} 
\usepackage{tabto}
\usepackage{thm-restate}
\usepackage{xcolor}
\usepackage[colorinlistoftodos,prependcaption,textsize=scriptsize]{todonotes}
\usepackage[colorlinks=true,linkcolor=blue,anchorcolor=blue,citecolor=red,urlcolor=magenta]{hyperref}
\usepackage[capitalize]{cleveref}
\usepackage{tocloft}
\usepackage{svg}

\definecolor{myblue}{RGB}{0,0,128}
\definecolor{myblue2}{RGB}{0,32,96}
\definecolor{myblue3}{RGB}{0,64,64}
\definecolor{myblue4}{RGB}{0,96,32}
\definecolor{myblue5}{RGB}{0,128,0}
\definecolor{myblue6}{RGB}{32,96,0}
\definecolor{myblue7}{RGB}{64,64,0}
\definecolor{myblue8}{RGB}{96,32,0}
\definecolor{myblue9}{RGB}{128,0,0}

\newtheorem{theorem}{Theorem}

\newtheorem{lemma}[theorem]{Lemma}

\newtheorem{proposition}[theorem]{Proposition}

\definecolor{ballblue}{rgb}{0.13, 0.67, 0.8}

\renewcommand{\det}{\operatorname{det}}

\usepackage{scalerel}

\def\C{\mathbb{C}}

\def\E{\mathcal{E}}

\def\0{\mathbf{0}}

\def\sgn{\operatorname{sgn}}

\begin{document}

\title{Unambiguous discrimination of quantum sequences with non-repeating elements}
\author{Shayeef Murshid\thanks{Electronics and Communication Sciences Unit, Indian Statistical Institute, 203 B. T. Road, Kolkata 700108, India}
\and Tathagata Gupta\thanks{Department of Physics, Indian Institute of Technology Madras, Chennai 600036, India}
\and Somshubhro Bandyopadhyay\thanks{Department of Physical Sciences, Bose Institute, EN 80, Bidhannagar, Kolkata 700091, India}}

\maketitle

\begin{abstract}
We consider unambiguous discrimination of quantum sequences of length $k$ whose elements are selected uniformly and without repetition from a set of $N$ linearly independent pure quantum states with equal real inner product $s$. For $s>0$, we compute the optimum success probability and show that it is achieved by fixed local measurements. For $s<0$, we compute the optimum success probability for $k=N$ and give lower and upper bounds for $k<N$. The lower bound is achievable by a local protocol. As a byproduct, we prove that a sequence of length $N$ constructed without repetition from any set of $N$ linearly independent pure states can be unambiguously identified with optimum probability given by the determinant of the Gram matrix of the set.
\end{abstract}

\section{Introduction}
In quantum sequence discrimination, the objective is to identify an unknown sequence of finite length whose elements are drawn from a known (parent) set of pure or mixed quantum states \cite{gupta2024unambiguous,gupta2024optimal}. Since every possible sequence is a tensor product of its constituent states, sequence discrimination is a state discrimination problem involving product states \cite{bergou200411,chefles2000quantum}. If the parent states are mutually orthogonal, the sequence can be determined exactly. If, on the other hand, the parent states are not mutually orthogonal, perfect discrimination is, in general, impossible. In this case, one would adopt a well-defined state discrimination measure to quantify how well the sequences can be distinguished. Problems of this kind arise in quantum key distribution \cite{bennett1992quantum,scarani2009security,cerutti2024optimal}, multiple-copy state discrimination \cite{acin2005multiple,calsamiglia2010local,higgins2011multiple}, and quantum change-point detection \cite{sentis2016quantum,sentis2017exact,mohan2023generalized,banerjee2023quantum}.

Consider now a parent set of pure states and the set of all possible sequences of some fixed length. These sequences are linearly independent if and only if the parent states are linearly independent \cite{chefles2004unambiguous}. In the linearly dependent case, one considers minimum-error discrimination, where the average probability of error is minimized \cite{helstrom1969quantum}. In the linearly independent case, one can consider either minimum-error or unambiguous discrimination, where an inconclusive outcome is allowed but never an incorrect identification \cite{jaeger1995optimal,chefles1998unambiguous}. In both cases the measure is the success probability, i.e., the average probability that the state is correctly identified, and the optimum is its maximum over all measurements. Both optimization problems can be formulated as semidefinite programs (SDPs) \cite{boyd2004convex,eldar2003designing,eldar2003semidefinite}, and closed-form solutions are known only in special cases \cite{helstrom1969quantum,jaeger1995optimal,sun2001optimum,roa2011conclusive}.

As in a state discrimination problem, in sequence discrimination we consider two questions. The first is to compute the optimum value of the measure under consideration and the second is to find the measurement that attains it. For the latter, a basic question is whether local measurements, i.e., measurements on individual elements, are sufficient or whether collective measurements are required.

The answers to these questions depend on how the sequences are constructed. Broadly speaking, the elements of a sequence are drawn either independently, i.e., with repetition, or subject to some constraint that correlates them, e.g., without repetition.

For sequences whose elements are drawn independently, whether from the same parent set or from different ones, both questions reduce to finding the optima for the parent sets and the corresponding measurements \cite{gupta2024optimal}. In particular, the optimum for the sequence is the product of the optima for the parent sets and is attained by fixed local measurements, i.e., each element is measured with the optimal measurement that corresponds to its parent set and no measurement depends on the outcome of another. This holds for both minimum-error and unambiguous discrimination. If the elements are not drawn independently, the optimal measurement may be local and fixed, local and adaptive \cite{acin2005multiple}, or collective \cite{calsamiglia2010local,sentis2016quantum}. The last case is an instance of \emph{quantum nonlocality without entanglement} \cite{bennett1999quantum,peres1991optimal,chitambar2013local,chitambar2013revisiting,croke2017difficulty,halder2019strong}.

In this paper we consider unambiguous discrimination of sequences whose elements are drawn without repetition. The parent set consists of $N$ linearly independent pure states with equal real inner product $s$ (sometimes referred to as overlap), where $-1/(N-1)<s<1$. The optimum success probability for distinguishing these states unambiguously is given by $(1-s)$ for $s>0$ and $[1+(N-1)s]$ for $s<0$ \cite{roa2011conclusive}. Thus, for $s>0$ the success probability does not depend on the number of states, whereas for $s<0$ it does and, in particular, is larger for any proper subset of the states.

We assume that the elements of a sequence of length $k\leq N$ are selected uniformly, and the no-repetition condition implies that no state appears more than once. The sequence discrimination problem thus defined was posed in Ref.~\cite{gupta2024unambiguous}. The simplest instance, $N=3$ and $k=2$ with $s>0$, was studied in Ref.~\cite{murshid2026quantum}, where it was shown that local measurements achieve the optimum. The same was conjectured for all $N\geq3$ and $2\leq k\leq N$.

For $s>0$, we exactly compute the optimum success probability (Theorem~\ref{thm1}). It is given by $(1-s)^k$ for $k<N$ and $(1-s)^{N-1}[1+(N-1)s]$ for $k=N$, and is achieved by fixed local measurements, thereby proving the conjecture of Ref.~\cite{murshid2026quantum} for unambiguous discrimination. In particular, each local measurement is the measurement that unambiguously distinguishes the members of the parent set in an optimal way. Note that for $k<N$, every measurement outcome must be conclusive and an inconclusive outcome at any position leads to failure, whereas for $k=N$, at most one outcome can be inconclusive. We further note that for $k<N$, the optimum turns out to be the same as for independently drawn elements \cite{gupta2024unambiguous}, although the sequences with non-repeating elements are only a subset of those.

For $s<0$, we compute the optimum success probability for $k=N$ (Theorem~\ref{thm2}) and give lower and upper bounds for $k<N$ (Proposition~\ref{prop:bounds}). The lower bound is achieved by a local protocol. For $k=N$, this protocol, however, does not achieve the optimum (Proposition~\ref{prop:strict}). The question whether local measurements achieve the optimum for $s<0$ remains open.

For $k=N$, we further show that the optimum is the determinant of the Gram matrix of the parent set, and that this holds for any set of linearly independent pure states (Proposition~\ref{prop:det}).

As in Refs.~\cite{gupta2024unambiguous,murshid2026quantum}, the problem is posed as an SDP and the symmetry of the ensemble reduces it to finding the smallest eigenvalue of the Gram matrix of the sequences. This matrix is a principal submatrix of the Gram matrix of the sequences with repetition, and the latter is a tensor power of the Gram matrix of the parent set. We obtain the required eigenvalues from the antisymmetric eigenvectors of this tensor power, which vanish on every sequence in which an element repeats. For $k=N$, we use a result due to Schur.

Section~\ref{secud} briefly reviews unambiguous discrimination. Section~\ref{sec2} formulates the problem and in Section~\ref{secres} we formally state the results. Section~\ref{sec3} discusses the SDP for unambiguous discrimination and reduces the problem to finding the smallest eigenvalue of the Gram matrix. In Section~\ref{sec4} we obtain the required eigenvalues of the Gram matrix and in Section~\ref{sec5} we prove the results. In Section~\ref{sec6} we summarize the results and briefly outline the open problems.

\section{Unambiguous discrimination}\label{secud}

Let $\E=\{(\eta_i,\ket{\chi_i})\}_{i=1}^{m}$ be an ensemble of pure states
with prior probabilities $\eta_i$. An unambiguous discrimination
measurement has $(m+1)$ outcomes with positive operators
$M_0,M_1,\ldots,M_m$. Outcome $i\geq1$ identifies $\ket{\chi_i}$ without
error and outcome $0$ is inconclusive. Thus
\begin{equation}
\tr\!\left(M_i\dyad{\chi_j}\right)=p_i\delta_{ij},
\qquad i,j=1,\ldots,m,
\end{equation}
where $p_i$ is the probability of identifying $\ket{\chi_i}$, and
\begin{equation}
M_0=\mathbbm{1}-\sum_{i=1}^{m}M_i\succeq0.
\end{equation}
Unambiguous discrimination with $p_i>0$ for every $i$ is possible if and
only if the states are linearly independent \cite{chefles1998unambiguous}.

The success probability of the measurement is the average probability of
identifying the state,
\begin{equation}\label{eq:ps-gen}
p_{\mathrm{s}}=\sum_{i=1}^{m}\eta_i p_i.
\end{equation}
The optimum success probability of $\E$ is
\begin{equation}\label{eq:popt-gen}
p_{\mathrm{opt}}(\E)=\max\, p_{\mathrm{s}},
\end{equation}
where the maximum is over all unambiguous discrimination measurements for
$\E$.

\section{Problem setup}\label{sec2}

Consider $N \geq 3$ linearly independent normalized pure states in
$\C^N$ with the same real pairwise inner product $s$. Such a set exists
precisely when $-1/(N-1)<s<1$ \cite{roa2011conclusive}. We denote it by
\begin{equation}
\mathcal S_N=\left\{\ket{\psi_i}\in\C^N:\ i\in[N],\quad
\braket{\psi_i}{\psi_j}=s\ \text{for }i\neq j\right\},
\end{equation}
where $[N]=\{1,2,\ldots,N\}$.

Following Ref.~\cite{gupta2024unambiguous}, a sequence of length $k$ is
specified by a function $f:[k]\to[N]$, and its state is
\begin{equation}\label{eq:seqstate}
\ket{\psi_f}=\ket{\psi_{f(1)}}\otimes\cdots\otimes\ket{\psi_{f(k)}}.
\end{equation}
Let $\mathcal F(k,N)$ be the set of all functions from $[k]$ to $[N]$ and
$\mathcal G(k,N)\subseteq\mathcal F(k,N)$ the set of injective ones.\footnote{Note the order of the arguments. For the sets of functions it is that of the domain $[k]$ and the codomain $[N]$, as in Ref.~\cite{gupta2024unambiguous}. Sets of sequences, ensembles and Gram matrices carry the number of parent states first and the length of the sequence second, e.g., $\mathcal{T}_{N,k}$.} If the
elements are selected independently, every $f\in\mathcal F(k,N)$ can occur
and the possible sequences form the set \cite{gupta2024unambiguous}
\begin{equation}\label{eq:SNk}
\mathcal S_{N,k}=\left\{\ket{\psi_f}:f\in\mathcal F(k,N)\right\}.
\end{equation}
Here the elements are selected without repetition, with $2\leq k\leq N$. Only
the injective functions then occur, and the possible sequences are
\begin{equation}
\mathcal{T}_{N,k}=\left\{\ket{\psi_f}:f\in\mathcal G(k,N)\right\}.
\end{equation}
There are $N!/(N-k)!$ of them, against $N^k$ in $\mathcal S_{N,k}$. For
example, $\mathcal{T}_{3,2}$ consists of the six sequences
$\ket{\psi_i}\otimes\ket{\psi_j}$ with $i\neq j$, whereas
$\mathcal S_{3,2}$ also contains the three sequences
$\ket{\psi_i}\otimes\ket{\psi_i}$. The
elements of a sequence are correlated, since a state in one position is
excluded from every other. Let $\E_N$ and $\E_{N,k}$ be the uniform
ensembles on $\mathcal S_N$ and $\mathcal{T}_{N,k}$,
\begin{equation}
\E_N=\left\{\left(\frac{1}{N},\ket{\psi_i}\right):i\in[N]\right\},
\end{equation}
\begin{equation}\label{eq:gensemble}
\E_{N,k}=\left\{\left(\frac{(N-k)!}{N!},\ket{\psi_f}\right):
f\in\mathcal G(k,N)\right\}.
\end{equation}
The task is to identify a given sequence without error. This is possible
since the states of $\mathcal{T}_{N,k}$ are linearly independent, being a
subset of the product basis generated by $\mathcal S_N$. A measurement for
this purpose has one outcome for each $f\in\mathcal G(k,N)$ and one
inconclusive outcome, and outcome $f$ occurs only if the sequence is
$\ket{\psi_f}$. Let $p_f$ be the probability of successfully detecting
$\ket{\psi_f}$. The success probability, as defined in \eqref{eq:ps-gen}, is
given by
\begin{equation}\label{eq:psucc}
p_{\mathrm{s}}=\frac{(N-k)!}{N!}\sum_{f\in\mathcal G(k,N)}p_f,
\end{equation}
and the optimum success probability $p_{\mathrm{opt}}(\E_{N,k})$ is its
maximum, as in \eqref{eq:popt-gen}.
Our objective is to find $p_{\mathrm{opt}}(\E_{N,k})$ and to determine whether
it could be achieved by local measurements, i.e., measurements on the individual
elements.

Note that sequence discrimination in general is not posed as a local
operations and classical communication (LOCC) problem
\cite{chitambar2014everything,watrous2018theory}. The question of whether the
optimum success probability is achieved by measuring the individual elements
or whether a collective measurement is needed does not require the systems to
be physically separated. Of course, these problems could be considered within
the framework of LOCC, as in Refs.~\cite{murshid2026quantum,banerjee2023quantum}.

For $s>0$ the ensemble $\E_{3,2}$ can be optimally discriminated
unambiguously by LOCC, although LOCC is suboptimal for minimum-error
discrimination \cite{murshid2026quantum}. It was conjectured there that the
unambiguous-discrimination result extends to all $N\geq3$ and
$2\leq k\leq N$. We prove this conjecture. For $s<0$ we find the optimum
for $k=N$ and give bounds for $k<N$.

\section{Results}\label{secres}

Our starting point is the optimum success probability for the parent set
\cite{roa2011conclusive},
\begin{equation}\label{eq:roa}
 p_{\mathrm{opt}}(\E_N)=
 \begin{cases}
  1-s, & 0\leq s<1,\\
  1+(N-1)s, & -\dfrac{1}{N-1}<s\leq0.
 \end{cases}
\end{equation}
For $s>0$ it does not depend on $N$, whereas for $s<0$ it decreases as $N$
increases. In both cases, there is an optimal measurement that detects every
state with the same probability.

A lower bound on $p_{\mathrm{opt}}(\E_{N,k})$ can be obtained from a local
protocol, i.e., one in which only the individual elements are measured. The
measurements may be carried out sequentially. In particular, the
measurement at each position is the optimal unambiguous measurement for the
set of states from which the element has been selected. For example, if the first measurement
is successful and identifies a particular state, then the measurement on the
second element is the one that is optimal for the updated set, i.e., the
remaining $(N-1)$ states. In general, once the first $(j-1)$ elements
have been identified, the $j^{\mathrm{th}}$ element is selected from the
remaining $(N-j+1)$ states, and by
Eq.~\eqref{eq:roa} it is identified with probability
\begin{equation}\label{eq:pm}
 q_j=
 \begin{cases}
  1-s, & s\geq0,\\
  1+(N-j)s, & s\leq0.
 \end{cases}
\end{equation}
Updating the measurements is not necessary for $s>0$, as
\eqref{eq:pm} makes clear \cite{murshid2026quantum}.

For $k<N$, the sequence is identified in this protocol if and only if every
element is identified. So the success probability of the local protocol is
\begin{equation}\label{eq:seq-k}
 p_{\mathrm{loc}}(N,k)=q_1q_2\cdots q_k,\qquad k<N.
\end{equation}
For $k=N$, the protocol succeeds even if one of the measurement outcomes is
inconclusive. If the first $(N-1)$ measurements are successful, one
can immediately infer the identity of the remaining state without measuring
it. This occurs with probability $q_1q_2\cdots q_{N-1}$. Now suppose that
during one such protocol a measurement outcome turns out inconclusive. Let
that be for the $r^{\mathrm{th}}$ element of the sequence, with $r\leq N-1$. This
occurs with probability $q_1\cdots q_{r-1}(1-q_r)$, where the product
$q_1\cdots q_{r-1}$ is absent for $r=1$. An inconclusive outcome
tells nothing about the state.\footnote{For equally likely states with equal inner
product there is an optimal unambiguous measurement that detects every
state with the same probability. For this measurement, the inconclusive
outcome is equally likely for each of them. In the SDP \eqref{sdp1} this is the solution
$P=\lambda_{\min}(\Gamma)\mathbbm{1}$, where $\lambda_{\min}(\Gamma)$ is the
smallest eigenvalue of the Gram matrix.} So at this point the problem reduces to
the task of identifying a sequence of length $(N-r)$ whose elements are
drawn, without repetition, from the set of $(N-r+1)$ states that are yet to
be identified. This is the case $k<N$ considered above, mutatis mutandis.
Since the $r^{\mathrm{th}}$ outcome is inconclusive, all the remaining $(N-r)$
measurements must be successful. The $(r+1)^{\mathrm{th}}$ element is one of the
$(N-r+1)$ states yet to be identified, and by \eqref{eq:pm} the
probability with which it is correctly identified is $q_r$. The
$(r+2)^{\mathrm{th}}$ element is then one of $(N-r)$ states and is identified with
probability $q_{r+1}$, and so on. All of them are therefore identified with
probability $q_rq_{r+1}\cdots q_{N-1}$, and then the identity of the
$r^{\mathrm{th}}$ element, for which the outcome was inconclusive, can be inferred.
Adding these mutually exclusive cases,
\begin{equation}\label{eq:seq-nn}
\begin{aligned}
 p_{\mathrm{loc}}(N,N)
 &=q_1\cdots q_{N-1}+\sum_{r=1}^{N-1}\bigl[q_1\cdots q_{r-1}(1-q_r)\bigr]\bigl[q_r\cdots q_{N-1}\bigr]\\
 &=\left[1+\sum_{r=1}^{N-1}(1-q_r)\right]q_1q_2\cdots q_{N-1}.
\end{aligned}
\end{equation}
We therefore have our first result.

\begin{proposition}\label{prop:lower}
For $N\geq3$, $2\leq k\leq N$, and $-\frac{1}{N-1}<s<1$,
\begin{equation}\label{eq:lower}
 p_{\mathrm{opt}}(\E_{N,k})\geq p_{\mathrm{loc}}(N,k),
\end{equation}
where $p_{\mathrm{loc}}(N,k)$ is given by Eqs.~\eqref{eq:seq-k} and \eqref{eq:seq-nn}.
\end{proposition}

We now consider the cases with positive and negative overlaps one by one.

\subsection{Positive overlap}
For $s>0$, from \eqref{eq:pm} we have $q_j=1-s$ for every $j$.
Eqs.~\eqref{eq:seq-k} and \eqref{eq:seq-nn} then give
\begin{subequations}\label{eq:seq-pos}
\begin{alignat}{2}
 \smash{\raisebox{-0.95\baselineskip}{$\displaystyle
 p_{\mathrm{loc}}(N,k)=\left\{\vphantom{\begin{array}{l}
 (1-s)^k\\[0.9ex](1-s)^{N-1}\bigl[1\bigr]\end{array}}\right.$}}\;
 &(1-s)^k, &\qquad & k<N, \label{eq:seq-pos-k}\\
 &(1-s)^{N-1}\bigl[1+(N-1)s\bigr], && k=N. \label{eq:seq-pos-nn}
\end{alignat}
\end{subequations}
These are the success probabilities of the local protocols of
Ref.~\cite{murshid2026quantum}. Our main result is that the inequality (\ref{eq:lower}) becomes an equality
for $s>0$ and that the local protocol achieves the optimum value.

\begin{theorem}\label{thm1}
For $N\geq3$, $2\leq k\leq N$, and $0\leq s<1$, the optimum success probability for unambiguous
discrimination of $\E_{N,k}$ is
\begin{subequations}\label{eq:thm-pos}
\begin{alignat}{2}
 \smash{\raisebox{-0.95\baselineskip}{$\displaystyle
 p_{\mathrm{opt}}(\E_{N,k})=\left\{\vphantom{\begin{array}{l}
 (1-s)^k\\[0.9ex](1-s)^{N-1}\bigl[1\bigr]\end{array}}\right.$}}\;
 &(1-s)^k, &\qquad & k<N, \label{eq:thm-pos-k}\\
 &(1-s)^{N-1}\bigl[1+(N-1)s\bigr], && k=N. \label{eq:thm-pos-nn}
\end{alignat}
\end{subequations}
The optimum value is attained by fixed local measurements on the
individual elements.
\end{theorem}

\subsection{Negative overlap}
For $s<0$, from \eqref{eq:pm} we have $q_j=1+(N-j)s$. This implies
that the optimal measurement is not the same at every position. In
particular, it depends on the set of states from which the element at that
position has been selected, and $q_j$ depends on the cardinality of this
set. For example, if both elements of a sequence of
$\E_{3,2}$ are measured for $\E_3$, the sequence is identified with probability
$(1+2s)^2$. If instead the second measurement corresponds to the remaining
two states once the first has been identified, the probability increases to
$(1+2s)(1+s)$. In general, Eqs.~\eqref{eq:seq-k} and \eqref{eq:seq-nn} give
\begin{subequations}\label{eq:one-way}
\begin{equation}\label{eq:one-way-k}
 p_{\mathrm{loc}}(N,k)
 =\prod_{j=1}^{k}\bigl[1+(N-j)s\bigr],\qquad k<N,
\end{equation}
\begin{equation}\label{eq:one-way-nn}
 p_{\mathrm{loc}}(N,N)
 =\left[1-\frac{N(N-1)}{2}s\right]\prod_{j=1}^{N-1}\bigl[1+(N-j)s\bigr].
\end{equation}
\end{subequations}
Our third result gives the optimum for $k=N$.

\begin{theorem}\label{thm2}
For $N\geq3$ and $-\frac{1}{N-1}<s\leq0$, the optimum success probability for
$k=N$ is
\begin{equation}\label{eq:neg-nn}
 p_{\mathrm{opt}}(\E_{N,N})=(1-s)^{N-1}\bigl[1+(N-1)s\bigr].
\end{equation}
\end{theorem}

Observe that for $k=N$, the optimum is the same function of $s$ for
$-1/(N-1)<s<1$. The local protocol that achieves the optimum value for $s>0$, however, does not achieve the optimum value in Eq.~\eqref{eq:neg-nn}.

\begin{proposition}\label{prop:strict}
For $N\geq3$ and $-\frac{1}{N-1}<s<0$,
\begin{equation}\label{eq:strict}
 p_{\mathrm{loc}}(N,N)<p_{\mathrm{opt}}(\E_{N,N}),
\end{equation}
where $p_{\mathrm{loc}}(N,N)$ is given by Eq.~\eqref{eq:one-way-nn} and
$p_{\mathrm{opt}}(\E_{N,N})$ by Eq.~\eqref{eq:neg-nn}.
\end{proposition}

For $k<N$, we have lower and upper bounds. The upper bound involves two
functions of $s$.

To define the first, note that two sequences of
$\mathcal{T}_{N,k}$ that differ at exactly $d$ positions have inner product
$s^d$. Let $n_d$ be the number of sequences of $\mathcal{T}_{N,k}$ that
differ from a given sequence at exactly $d$ positions. This number is the
same for every sequence. A counting argument\footnote{The $d$ positions can
be chosen in $\binom{k}{d}$ ways. They are assigned distinct labels from
the $(N-k+d)$ labels that are not present in the other positions, and this
can be done in $(N-k+d)!/(N-k)!$ ways. Now, in some of these, a position
receives its original label, so the sequence does not differ at that
position. Such assignments therefore need to be excluded. This is what the
sum over $i$ does. Its term with index $i$ counts the assignments in which
$i$ given positions receive their original labels. The count does not
depend on the given sequence.} gives
\begin{equation}\label{eq:nd}
n_d=\binom{k}{d}\sum_{i=0}^{d}(-1)^i\binom{d}{i}\frac{(N-k+d-i)!}{(N-k)!}.
\end{equation}
The sum of the inner products of a given sequence with all the sequences of
$\mathcal{T}_{N,k}$ is therefore
\begin{equation}\label{eq:R}
R_{N,k}(s)=\sum_{d=0}^{k}n_d\,s^d.
\end{equation}
The second function is $(1-s)^{k-1}[1+(N-1)s]$. We show in
Section~\ref{sec5} that the optimum success probability cannot exceed
either of them.

\begin{proposition}\label{prop:bounds}
For $N\geq3$, $2\leq k<N$, and $-\frac{1}{N-1}<s\leq0$,
\begin{equation}\label{eq:bounds}
 p_{\mathrm{loc}}(N,k)\leq p_{\mathrm{opt}}(\E_{N,k})
 \leq\min\bigl\{R_{N,k}(s),\,(1-s)^{k-1}[1+(N-1)s]\bigr\},
\end{equation}
where $p_{\mathrm{loc}}(N,k)$ is given by Eq.~\eqref{eq:one-way-k}.
\end{proposition}

\subsection{Arbitrary parent set}
For $k=N$, the optimum in Eqs.~\eqref{eq:thm-pos-nn} and \eqref{eq:neg-nn}
is the determinant of the Gram matrix of $\mathcal S_N$. We show that this
holds for any parent set. In particular, the inner products need not be
equal or real.

\begin{proposition}\label{prop:det}
Let $A$ be the Gram matrix of a set of $N$ linearly independent pure states
and consider the $N!$ sequences of length $N$ in which every state of the
set appears once. If these sequences are equally likely, the optimum success
probability is
\begin{equation}\label{eq:detA}
p_{\mathrm{opt}}=\det A.
\end{equation}
\end{proposition}

To prove these results we first relate the optimum success probability to
the spectrum of the Gram matrix.

\section{Optimum success probability and the Gram matrix}\label{sec3}

Let $\E=\{(\eta_i,\ket{\chi_i})\}_{i=1}^{m}$ be an ensemble of linearly
independent pure states with prior probabilities $\eta_i$. Let $\Gamma$ be its
Gram matrix, with entries $\Gamma_{ij}=\braket{\chi_i}{\chi_j}$, and let
$P=\operatorname{diag}(p_1,\ldots,p_m)$, where $p_i$ is the probability of
identifying $\ket{\chi_i}$. The optimum success probability is
obtained by solving the SDP \cite{eldar2003semidefinite,gupta2024unambiguous}
\begin{equation}\label{sdp1}
\begin{aligned}
\text{maximize}\quad & \sum_{i=1}^{m}\eta_i p_i\\
\text{subject to}\quad & \Gamma-P\succeq0,\\
                       & P\succeq0.
\end{aligned}
\end{equation}

First we observe that the smallest eigenvalue of the Gram matrix is a lower
bound on the optimum success probability irrespective of the prior
probabilities. For a Hermitian matrix $A$ we denote its smallest eigenvalue by
$\lambda_{\min}(A)$.

\begin{lemma}\label{grammin}
Let $\E$ be an ensemble of linearly independent pure states with Gram matrix
$\Gamma$. Then
\begin{equation}\label{eq:lb-gram}
p_{\mathrm{opt}}(\E)\geq\lambda_{\min}(\Gamma).
\end{equation}
\end{lemma}
\begin{proof}
The choice $P=\lambda_{\min}(\Gamma)\mathbbm{1}$ satisfies both
$\Gamma-P\succeq0$ and $P\succeq0$. Therefore, it is a feasible solution
of the SDP \eqref{sdp1}. For this choice, we then have
\begin{equation}
\sum_{i}\eta_ip_i=\lambda_{\min}(\Gamma)\sum_{i}\eta_i=\lambda_{\min}(\Gamma).
\end{equation}
Thus the optimum success probability is at least
$\lambda_{\min}(\Gamma)$.
\end{proof}

The lower bound in Lemma~\ref{grammin} was shown to be attained for $\E_{3,2}$ by a
symmetry argument \cite{murshid2026quantum}. We use the symmetry to extend the
result to $\E_{N,k}$. For $f,g\in\mathcal F(k,N)$ let
\begin{equation}
d_H(f,g)=\bigl|\{i\in[k]:f(i)\neq g(i)\}\bigr|
\end{equation}
be the number of positions at which the two sequences differ. Each such
position contributes a factor $s$ to the inner product of the sequences. The
Gram matrix $\Gamma(N,k)$ of $\mathcal{T}_{N,k}$ therefore has entries
\begin{equation}\label{eq:gram-entries}
\Gamma(N,k)_{f,g}=s^{d_H(f,g)},\qquad f,g\in\mathcal G(k,N).
\end{equation}
The diagonal entries are equal to $1$ for every $s$, including $s=0$. The
matrix depends on the states only through $s$. For example, for $N=3$ and
$k=2$ the sequences $\ket{\psi_1}\otimes\ket{\psi_2}$ and
$\ket{\psi_1}\otimes\ket{\psi_3}$ differ at one position and the
corresponding entry is $s$, whereas $\ket{\psi_1}\otimes\ket{\psi_2}$ and
$\ket{\psi_2}\otimes\ket{\psi_1}$ differ at both positions and the
corresponding entry is $s^2$. The matrix $\Gamma(3,2)$ is given in
Section~\ref{sec4}.

\begin{proposition}\label{grammin2}
For $-1/(N-1)<s<1$,
\begin{equation}\label{eq:popt-gram}
p_{\mathrm{opt}}(\E_{N,k})=\lambda_{\min}\bigl[\Gamma(N,k)\bigr].
\end{equation}
\end{proposition}
\begin{proof}
Let $n=N!/(N-k)!$ and $\Gamma=\Gamma(N,k)$. Since the states of $\E_{N,k}$
are equally likely, the optimum success probability is the optimum value
of \eqref{sdp1} with $\eta_i=1/n$, i.e., the maximum of $\frac{1}{n}\tr P$,
where the maximum is taken over all feasible $P$. By Lemma~\ref{grammin},
\begin{equation}
\max_{P}\frac{1}{n}\tr P\geq\lambda_{\min}(\Gamma).
\end{equation}
We now prove the reverse inequality.

The symmetric group $\mathrm{Sym}(N)$ acts on $\mathcal G(k,N)$ by relabeling,
$f\mapsto\pi\circ f$. For $\pi\in \mathrm{Sym}(N)$ let $\Pi_\pi$ be the permutation
matrix with entries
\begin{equation}
(\Pi_\pi)_{f,g}=\delta_{f,\pi\circ g},\qquad f,g\in\mathcal G(k,N).
\end{equation}
For any matrix $M$ indexed by $\mathcal G(k,N)$ we then have
\begin{equation}\label{eq:conj}
\bigl(\Pi_\pi^\top M\,\Pi_\pi\bigr)_{f,g}=M_{\pi\circ f,\pi\circ g}.
\end{equation}
Since $\pi$ is a bijection, $\pi[f(i)]\neq\pi[g(i)]$ if and only if
$f(i)\neq g(i)$. Hence $d_H(\pi\circ f,\pi\circ g)=d_H(f,g)$ and, by
\eqref{eq:gram-entries} and Eq.~\eqref{eq:conj},
\begin{equation}\label{eq:gamma-inv}
\Pi_\pi^\top\Gamma\,\Pi_\pi=\Gamma,
\qquad \pi\in \mathrm{Sym}(N).
\end{equation}
The action is transitive, i.e., for any $f,g\in\mathcal G(k,N)$ there is a
$\sigma\in \mathrm{Sym}(N)$ such that $g=\sigma\circ f$. The reason is that any ordered
$k$-tuple of distinct labels is mapped to any other by some permutation of
$[N]$.

Let $P^\star=\operatorname{diag}(p^\star_f)$ be an optimal solution of
\eqref{sdp1}. By Eq.~\eqref{eq:conj}, for every $\pi\in \mathrm{Sym}(N)$, the matrix
$\Pi_\pi^\top P^\star\Pi_\pi$ is diagonal with entries $p^\star_{\pi\circ f}$.
This matrix is also a feasible solution because it is positive semidefinite and
\begin{equation}
\Gamma-\Pi_\pi^\top P^\star\Pi_\pi
=\Pi_\pi^\top\bigl(\Gamma-P^\star\bigr)\Pi_\pi
\succeq0.
\end{equation}
The objective value of $\Pi_\pi^\top P^\star\Pi_\pi$ is the same as that of
$P^\star$ because conjugation by a permutation matrix preserves the trace. Now, the feasible set is convex and the
objective function $\frac{1}{n}\tr P$ is linear in $P$. Therefore, the average
\begin{equation}
\overline{P}=\frac{1}{N!}\sum_{\pi\in \mathrm{Sym}(N)}
\Pi_\pi^\top P^\star\Pi_\pi
\end{equation}
is also feasible and optimal. It is diagonal with entries
\begin{equation}\label{eq:pbar}
\overline{p}_f=\frac{1}{N!}\sum_{\pi\in \mathrm{Sym}(N)}p^\star_{\pi\circ f}.
\end{equation}
For $g=\sigma\circ f$ we have
\begin{equation}
\overline{p}_g=\frac{1}{N!}\sum_{\pi\in \mathrm{Sym}(N)}p^\star_{\pi\circ\sigma\circ f}
=\overline{p}_f,
\end{equation}
because $\pi\mapsto\pi\circ\sigma$ is a bijection of $\mathrm{Sym}(N)$. Since the action
is transitive, the diagonal entries of $\overline{P}$ are all equal, i.e.,
$\overline{P}=p\,\mathbbm{1}$. The corresponding objective value is
$\frac{1}{n}\tr\overline{P}=p$. So $p$ is the optimum success probability.
The feasibility condition then gives $\Gamma-p\,\mathbbm{1}\succeq0$, i.e.,
$p\leq\lambda_{\min}(\Gamma)$.
\end{proof}

By Proposition~\ref{grammin2}, Theorems~\ref{thm1} and \ref{thm2} and
Proposition~\ref{prop:bounds} are therefore statements about the smallest
eigenvalue of $\Gamma(N,k)$.

\section{Eigenvalues of the Gram matrix}\label{sec4}

We now obtain the eigenvalues of $\Gamma(N,k)$ that are needed to prove our
results. For this, we relate $\Gamma(N,k)$ to two other matrices. The first
is the Gram matrix of $\mathcal S_N$,
\begin{equation}\label{eq:Am}
A_N=(1-s)\mathbbm{1}_N+sJ_N,
\end{equation}
where $J_N$ is the $N\times N$ matrix whose entries are all equal to $1$.
The vector whose entries are all equal to $1$ is an eigenvector of $A_N$
with eigenvalue $[1+(N-1)s]$. Every vector orthogonal to it is an
eigenvector of $A_N$ with eigenvalue $(1-s)$, and these vectors form a
subspace of dimension $(N-1)$. For example,
\begin{equation}
A_3=\begin{pmatrix}1&s&s\\ s&1&s\\ s&s&1\end{pmatrix}.
\end{equation}

The second is the Gram matrix $\Gamma_{\mathrm{rep}}(N,k)$ of the set
$\mathcal S_{N,k}$ in \eqref{eq:SNk}, in which the labels may repeat. The
entries of $\Gamma_{\mathrm{rep}}(N,k)$ are $s^{d_H(f,g)}$, where
$f,g\in\mathcal F(k,N)$. Since $\mathcal S_{N,k}$ consists of all the $k$-fold products of the parent
states, we have \cite{gupta2024unambiguous}
\begin{equation}\label{eq:Gamma-rep}
\Gamma_{\mathrm{rep}}(N,k)=A_N^{\otimes k}.
\end{equation}
Now, the sequences of $\mathcal{T}_{N,k}$ are among those of
$\mathcal S_{N,k}$. Therefore, $\Gamma(N,k)$ is a principal submatrix of
$\Gamma_{\mathrm{rep}}(N,k)$, obtained by deleting the rows and columns
labeled by the sequences in which a label repeats. Note that the smallest
eigenvalue of a principal submatrix of a Hermitian matrix cannot be smaller
than that of the matrix \cite{horn2012matrix}. Thus we have
\begin{equation}\label{eq:psub}
\lambda_{\min}\bigl[\Gamma(N,k)\bigr]
\geq\lambda_{\min}\bigl[\Gamma_{\mathrm{rep}}(N,k)\bigr].
\end{equation}

The following lemma shows how to obtain eigenvalues of $\Gamma(N,k)$ from
the eigenvectors of $A_N$.\footnote{The lemma and its proof hold for any
set of $N$ linearly independent pure states. Let $A$ be the Gram matrix of
such a set and let $\lambda_1\leq\lambda_2\leq\cdots\leq\lambda_N$ be the
eigenvalues of $A$. Then the Gram matrix of the sequences of length $k$
formed without repetition is a principal submatrix of $A^{\otimes k}$, and
its smallest eigenvalue lies between $\lambda_1^k$ and
$\lambda_1\lambda_2\cdots\lambda_k$. In general, however, this eigenvalue
is only a lower bound on the optimum success probability
(Lemma~\ref{grammin}).}

\begin{lemma}\label{lem:anti}
Let $k\leq N$ and let $a_1,\ldots,a_k$ be linearly independent eigenvectors
of $A_N$ with eigenvalues $\lambda_1,\ldots,\lambda_k$, respectively. Then
$\lambda_1\lambda_2\cdots\lambda_k$ is an eigenvalue of $\Gamma(N,k)$.
\end{lemma}
\begin{proof}
Consider the vector
\begin{equation}\label{eq:w}
w=\sum_{\sigma\in\mathrm{Sym}(k)}\sgn(\sigma)\,
a_{\sigma(1)}\otimes\cdots\otimes a_{\sigma(k)}.
\end{equation}
Each term in the sum is an eigenvector of $A_N^{\otimes k}$ with eigenvalue
$\lambda_1\lambda_2\cdots\lambda_k$. Therefore, if $w\neq0$, then $w$ is
also an eigenvector of $A_N^{\otimes k}$ with the same eigenvalue.

The entry of $w$ labeled by $f\in\mathcal F(k,N)$ is
\begin{equation}\label{eq:wf}
w_f=\sum_{\sigma\in\mathrm{Sym}(k)}\sgn(\sigma)
\prod_{j=1}^{k}\bigl(a_{\sigma(j)}\bigr)_{f(j)}.
\end{equation}
The right-hand side of \eqref{eq:wf} is the determinant of the
$k\times k$ matrix with entries $(a_i)_{f(j)}$. Since $a_1,\ldots,a_k$ are
linearly independent, this determinant is not zero for at least one $f$.
Thus $w\neq0$. If a label repeats in $f$,
then two columns of this matrix are equal and we have $w_f=0$. Thus $w$
vanishes on every sequence in which a label repeats. Now, $\Gamma(N,k)$ is
obtained from $A_N^{\otimes k}$ by deleting the rows and columns labeled by
such sequences. It follows that the remaining entries of $w$ form an
eigenvector of $\Gamma(N,k)$ with eigenvalue
$\lambda_1\lambda_2\cdots\lambda_k$.
\end{proof}

We apply Lemma~\ref{lem:anti} with two choices of the vectors. For $k<N$, we
can choose all the vectors with eigenvalue $(1-s)$ because the
corresponding subspace has dimension $(N-1)$. Then, by Lemma~\ref{lem:anti},
\begin{equation}\label{eq:ev1}
(1-s)^k,\qquad k<N,
\end{equation}
is an eigenvalue of $\Gamma(N,k)$. For $k\leq N$, we can choose one vector
with eigenvalue $[1+(N-1)s]$ and the remaining vectors with eigenvalue
$(1-s)$. In this case, Lemma~\ref{lem:anti} shows that
\begin{equation}\label{eq:ev2}
(1-s)^{k-1}\bigl[1+(N-1)s\bigr],\qquad k\leq N,
\end{equation}
is also an eigenvalue of $\Gamma(N,k)$. Both statements hold for
$-1/(N-1)<s<1$.

For example, let $N=3$ and $k=2$. We write $ij$ for
$\ket{\psi_i}\otimes\ket{\psi_j}$ and order the sequences as $12$, $13$,
$21$, $23$, $31$, $32$. Then we have
\begin{equation}\label{eq:ex32}
\Gamma(3,2)=
\begin{pmatrix}
1&s&s^2&s^2&s^2&s\\
s&1&s^2&s&s^2&s^2\\
s^2&s^2&1&s&s&s^2\\
s^2&s&s&1&s^2&s^2\\
s^2&s^2&s&s^2&1&s\\
s&s^2&s^2&s^2&s&1
\end{pmatrix}.
\end{equation}
The vectors $a_1=(1,-1,0)^\top$ and $a_2=(0,1,-1)^\top$ are eigenvectors of
$A_3$ with eigenvalue $(1-s)$. For these vectors, \eqref{eq:w} gives
$w=a_1\otimes a_2-a_2\otimes a_1$. The entries of $w$ for the six sequences
form the vector
\begin{equation}
\widehat{w}=(1,-1,-1,1,1,-1)^\top.
\end{equation}
One can verify using Eq.~\eqref{eq:ex32} that
\begin{equation}
\Gamma(3,2)\,\widehat{w}=(1-s)^2\widehat{w}.
\end{equation}

For $k=N$, Lemma~\ref{lem:anti} shows that $(1-s)^{N-1}[1+(N-1)s]$ is an
eigenvalue of $\Gamma_N=\Gamma(N,N)$. It does not, however, show that this
is the smallest eigenvalue. For this, we use a result due to Schur
\cite{BapatSunder1986}.

\begin{lemma}\label{lem:schur}
For $-1/(N-1)<s<1$,
\begin{equation}\label{eq:min-eval}
\lambda_{\min}(\Gamma_N)=(1-s)^{N-1}\bigl[1+(N-1)s\bigr].
\end{equation}
\end{lemma}
\begin{proof}
For an $N\times N$ positive semidefinite matrix $A$, the \emph{Schur power
matrix} of $A$ is the $N!\times N!$ matrix $\tilde{A}$ with entries
\begin{equation}\label{eq:schur-def}
\tilde{A}_{\sigma,\tau}=\prod_{i=1}^{N}A_{\sigma(i),\tau(i)},
\qquad\sigma,\tau\in \mathrm{Sym}(N).
\end{equation}
Schur's theorem states that
\begin{equation}\label{eq:schur-thm}
\lambda_{\min}(\tilde{A})=\det A.
\end{equation}
For example, for $N=2$ and a real symmetric $A$, we have
\begin{equation}
\tilde{A}=
\begin{pmatrix}
A_{11}A_{22}&A_{12}^2\\
A_{12}^2&A_{11}A_{22}
\end{pmatrix},
\end{equation}
whose smallest eigenvalue is $A_{11}A_{22}-A_{12}^2=\det A$.

Now, the rows and columns of $\Gamma_N$ are labeled by the permutations
$\sigma,\tau\in\mathrm{Sym}(N)$, and the entries of $\Gamma_N$ are
$s^{d_H(\sigma,\tau)}$. For $A=A_N$, the product in \eqref{eq:schur-def}
equals $s^{d_H(\sigma,\tau)}$. Therefore, $\tilde{A}_N=\Gamma_N$. Since
$A_N$ is positive definite, from Eq.~\eqref{eq:schur-thm} we get
\begin{equation}
\lambda_{\min}(\Gamma_N)=\det A_N.
\end{equation}
The lemma follows because the determinant of $A_N$ is the product of its
eigenvalues.
\end{proof}

\section{Proofs of the main results}\label{sec5}

We now prove Theorems~\ref{thm1} and \ref{thm2} and
Propositions~\ref{prop:strict}, \ref{prop:bounds} and \ref{prop:det}.

\begin{proof}[Proof of Theorem~\ref{thm1}]
Let $0\leq s<1$. Then $(1-s)$ is the smallest eigenvalue of $A_N$. From
Eq.~\eqref{eq:Gamma-rep}, we therefore have
\begin{equation}\label{eq:rep-min}
\lambda_{\min}\bigl[\Gamma_{\mathrm{rep}}(N,k)\bigr]=(1-s)^k.
\end{equation}
We first consider $k<N$. From \eqref{eq:psub} and Eq.~\eqref{eq:rep-min},
we get
\begin{equation}
\lambda_{\min}\bigl[\Gamma(N,k)\bigr]\geq(1-s)^k.
\end{equation}
On the other hand, by \eqref{eq:ev1}, $(1-s)^k$ is an eigenvalue of
$\Gamma(N,k)$. Hence
\begin{equation}
\lambda_{\min}\bigl[\Gamma(N,k)\bigr]=(1-s)^k,
\qquad k<N.
\end{equation}
For $k=N$, Lemma~\ref{lem:schur} gives
\begin{equation}
\lambda_{\min}\bigl[\Gamma(N,N)\bigr]=(1-s)^{N-1}\bigl[1+(N-1)s\bigr].
\end{equation}
By Proposition~\ref{grammin2}, these are the optimum success probabilities
stated in the theorem. They are achieved by measuring every element with the
optimal measurement for $\E_N$, which detects each state with probability
$(1-s)$, irrespective of the outcomes for the other elements.
\end{proof}

\begin{proof}[Proof of Theorem~\ref{thm2}]
The theorem follows from Proposition~\ref{grammin2} and
Lemma~\ref{lem:schur}.
\end{proof}

\begin{proof}[Proof of Proposition~\ref{prop:strict}]
Let $t=-s$, so that $0<t<1/(N-1)$. Dividing Eqs.~\eqref{eq:one-way-nn} and
\eqref{eq:neg-nn} by $[1+(N-1)s]$, we get
\begin{equation}\label{eq:ploc-t}
\frac{p_{\mathrm{loc}}(N,N)}{1+(N-1)s}
=\left[1+\frac{N(N-1)}{2}t\right]\prod_{m=1}^{N-2}(1-mt)
\end{equation}
and
\begin{equation}\label{eq:popt-t}
\frac{p_{\mathrm{opt}}(\E_{N,N})}{1+(N-1)s}=(1+t)^{N-1}.
\end{equation}
The right-hand side of Eq.~\eqref{eq:ploc-t} is a product of $(N-1)$
positive numbers.\footnote{The numbers $\bigl[1+\frac{N(N-1)}{2}t\bigr]$ and
$(1-mt)$, $m=1,\ldots,N-2$, are positive because $mt\leq(N-2)t<1$.} The sum
of these numbers is
\begin{equation}
1+\frac{N(N-1)}{2}t+\sum_{m=1}^{N-2}(1-mt)=(N-1)(1+t),
\end{equation}
with the arithmetic mean being $(1+t)$. Then by the inequality of arithmetic
and geometric means,\footnote{For positive numbers $x_1,\ldots,x_n$,
$x_1x_2\cdots x_n\leq\left[\frac{1}{n}(x_1+x_2+\cdots+x_n)\right]^n$,
with equality if and only if the numbers are all equal.}
\begin{equation}\label{eq:amgm}
\left[1+\frac{N(N-1)}{2}t\right]\prod_{m=1}^{N-2}(1-mt)\leq(1+t)^{N-1},
\end{equation}
where the equality holds only if the numbers are equal. In this case they
are not because $1-t<1+\frac{N(N-1)}{2}t$. The inequality is
therefore strict and the proposition follows from Eqs.~\eqref{eq:ploc-t} and
\eqref{eq:popt-t}.
\end{proof}

\begin{proof}[Proof of Proposition~\ref{prop:bounds}]
The lower bound is Proposition~\ref{prop:lower}. To obtain the upper bound,
note that by \eqref{eq:gram-entries} and the definition of $n_d$, the sum of
the entries of every row of $\Gamma(N,k)$ is $R_{N,k}(s)$. Therefore, the
vector whose entries are all equal to $1$ is an eigenvector of $\Gamma(N,k)$
with eigenvalue $R_{N,k}(s)$. By \eqref{eq:ev2},
$(1-s)^{k-1}[1+(N-1)s]$ is also an eigenvalue of $\Gamma(N,k)$. Since the
smallest eigenvalue cannot be larger than either of them, we have
\begin{equation}
\lambda_{\min}\bigl[\Gamma(N,k)\bigr]
\leq\min\bigl\{R_{N,k}(s),\,(1-s)^{k-1}[1+(N-1)s]\bigr\}.
\end{equation}
The upper bound now follows from Proposition~\ref{grammin2}.
\end{proof}

Note that for $s$ close to zero, $R_{N,k}(s)$ is the smaller of the two
upper bounds because $R_{N,k}(s)=1+k(N-k)s+O(s^2)$, whereas
$(1-s)^{k-1}[1+(N-1)s]=1+(N-k)s+O(s^2)$. Numerical computation
for $N\leq6$ indicates that the upper bound of
Proposition~\ref{prop:bounds} is in fact
the optimum.

\begin{proof}[Proof of Proposition~\ref{prop:det}]
Let $\Gamma$ be the Gram matrix of the $N!$ sequences. The rows and columns
of $\Gamma$ are labeled by the permutations
$\sigma,\tau\in\mathrm{Sym}(N)$ and its entries are
$\prod_{i=1}^{N}A_{\sigma(i),\tau(i)}$. Therefore, $\Gamma=\tilde{A}$, the
Schur power matrix of $A$ defined in \eqref{eq:schur-def}. By
Lemma~\ref{grammin} and Eq.~\eqref{eq:schur-thm}, we then have
\begin{equation}
p_{\mathrm{opt}}\geq\lambda_{\min}(\Gamma)=\det A.
\end{equation}

To prove the reverse inequality, consider the vector $v$ with entries
$v_\sigma=\sgn(\sigma)$. For this vector, we have
\begin{equation}
(\Gamma v)_\sigma
=\sum_{\tau\in\mathrm{Sym}(N)}\sgn(\tau)\prod_{i=1}^{N}A_{\sigma(i),\tau(i)}
=\sgn(\sigma)\det A,
\end{equation}
i.e., $\Gamma v=(\det A)\,v$. Now, let $P=\operatorname{diag}(p_\sigma)$ be
a feasible solution of the SDP \eqref{sdp1}. Then $\Gamma-P\succeq0$ gives
$v^\dagger(\Gamma-P)v\geq0$, i.e.,
\begin{equation}
\frac{1}{N!}\sum_{\sigma\in\mathrm{Sym}(N)}p_\sigma\leq\det A.
\end{equation}
The left-hand side is the success probability. Thus the optimum success
probability is at most $\det A$.
\end{proof}

Note that the symmetry of the parent set is not needed in this proof because
the entries of $v$ have the same magnitude.

\section{Discussion}\label{sec6}
In Ref.~\cite{gupta2024optimal}, the question of which measurements are
optimal when the elements of a sequence are not selected independently was
left open. One such instance is when the elements are selected without
repetition. Here we considered this case within the framework of unambiguous
discrimination. For $s>0$, we computed the optimum success probability and
showed that it is achieved by fixed local measurements. For $k<N$, it turns
out that this probability is the same as that for sequences in which
repetitions are allowed \cite{gupta2024unambiguous}. This is not what one
might have expected because the sequences without repetition form a proper
subset of
those with repetition and their elements are correlated. The proof shows
why this happens. The Gram matrix of the sequences with repetition has eigenvectors
corresponding to its smallest eigenvalue that are antisymmetric under the
exchange of positions. Such an eigenvector vanishes on every sequence in
which an element repeats. Therefore, it is also an eigenvector of the Gram
matrix of the sequences without repetition. This is possible for $k<N$ but
not for $k=N$. Thus for $s>0$, the correlations increase the optimum success probability only for $k=N$. There the whole sequence can be
identified even when one local outcome is inconclusive, and the optimum
increases from $(1-s)^N$ to $(1-s)^{N-1}[1+(N-1)s]$.

For $s<0$, the picture is incomplete. We found the optimum for $k=N$ and
only lower and upper bounds for $k<N$. For $k=N$, however, the local
protocol of Section~\ref{secres} does not achieve the optimum
(Proposition~\ref{prop:strict}).
For $k<N$, we do not know the optimum value, and for every $k$, we do not
know whether local measurements can achieve the optimum. If local measurements cannot, then these ensembles would
exhibit nonlocality without
entanglement for unambiguous discrimination when the overlap is negative
but not when it is positive.

The minimum-error part of the conjecture of Ref.~\cite{murshid2026quantum}
also remains open, i.e., whether LOCC is suboptimal for minimum-error
discrimination of $\E_{N,k}$ for all $N\geq3$, $2\leq k\leq N$ and $s>0$.
A further direction is complex inner products,
$\langle\psi_i|\psi_j\rangle=ae^{i\theta}$ for all $i<j$ with $a>0$, where
$a$ and $\theta$ must keep the Gram matrix positive definite
\cite{roa2011conclusive}. Our results concern $\theta=0$ and $\theta=\pi$. For $k=N$, the optimum is
the determinant of the Gram matrix of the parent set
(Proposition~\ref{prop:det}). The optimum for $k<N$ and the question of local
measurements remain open in this case.

\emph{Note added.} After completion of this work, we came across
Ref.~\cite{trureturing2026}, a public repository in which the result of
Theorem~\ref{thm1} is obtained by a similar argument. The case of negative
overlap is not considered there.

\section*{Acknowledgment}
TG acknowledges financial support from the ANRF National Post-Doctoral Fellowship (NPDF) under File No. PDF/2025/005147.

\end{document}